\documentclass[twocolumn]{aastex631}

\usepackage{amsmath}
\usepackage{amssymb}
\usepackage{booktabs}
\usepackage{graphicx}
\usepackage{multirow}
\usepackage{longtable}
\usepackage{array}
\usepackage{xcolor}

\shorttitle{Simulation-based Inference from LIM}
\shortauthors{Roy et al.}

\begin{document}

\title{Simulation-Based Inference for Line Intensity Mapping:\\
From Summary Statistics to Field-Level Analysis}

\author[0000-0001-5729-0246]{Anirban Roy}
\affiliation{Department of Physics, New York University, 726 Broadway, New York, NY, 10003, USA}  
\affiliation{Center for Computational Astrophysics, Flatiron Institute, New York, NY 10010, USA}
\correspondingauthor{Anirban Roy}
\email{ar8816@nyu.edu}

\author[0000-0003-3207-8868]{Matthew Ho}
\affiliation{Department of Astronomy, Columbia University, New York, NY, 10027}
\affiliation{School of Natural Sciences, Institute for Advanced Study, 1 Einstein Drive, Princeton, NJ 08540}

\author[0000-0002-2091-8738]{Anthony R. Pullen}
\affiliation{Department of Physics, New York University, 726 Broadway, New York, NY, 10003, USA}  
\affiliation{Center for Computational Astrophysics, Flatiron Institute, New York, NY 10010, USA}

\author[0000-0002-6748-6821]{Rachel S. Somerville}
\affiliation{Center for Computational Astrophysics, Flatiron Institute, New York, NY 10010, USA}

\begin{abstract}
Line intensity mapping (LIM) probes galaxy formation and large-scale structure through the collective, unresolved emission from spectral lines. Non-Gaussian intensity maps contain information beyond that captured by standard summary statistics. In this paper, we introduce \texttt{LIMference}, an end-to-end simulation-based inference pipeline for LIM summary statistics and maps based on neural posterior estimation. In a proof-of-concept application, we consider 8000 two-dimensional [C\,II] intensity maps at $z\simeq 3.4$ with Gaussian instrumental noise to jointly infer cosmological parameters $(\sigma_8,\Omega_m)$ and astrophysical parameters $(a_{\rm off},b_{\rm off})$, which respectively control the normalization and slope of the star formation rate--line luminosity relation. We compare five analyses across five train/test splits, which are the power spectrum, the pixel-intensity probability distribution function (PDF), their combination, a field-level convolutional network, and a field-level residual network (ResNet). We find that field-level inference using the ResNet lowers the mean absolute error of the posterior means by 36\% relative to the combined summaries and reduces the error on $\sigma_8$ by a factor of two, while the combined summaries yield slightly lower errors on $\Omega_m$. Parameter-wise diagnostics nevertheless reveal persistent posterior miscalibration in $b_{\rm off}$. Future work will extend this framework to more physically motivated models of galaxy formation to jointly constrain cosmology and the physical processes governing galaxy evolution with LIM observations.
\end{abstract}

\keywords{cosmology: observations --- large-scale structure of universe --- methods: statistical --- methods: data analysis --- intensity mapping}

\section{Introduction}
\label{sec:intro}

Line intensity mapping (LIM) is a prime target for current and future large-scale structure surveys because it traces the aggregate emission from unresolved galaxies across enormous cosmological volumes \citep{Kovetz2017, BernalKovetz2022}. Instead of detecting target galaxies one by one, LIM measures the collective emissions within several frequency bands and thus is naturally sensitive to structure formation as well as the star formation history (SFH) and state of the interstellar medium across cosmic time \citep{Kovetz2019-astro-cosmo}. Bright transitions such as [C\,{\sc ii}], [O\,{\sc iii}], [O\,{\sc ii}], and the rotational ladder of CO trace photodissociation regions, ionized gas, metallicity, and cold mass fraction over a broad redshift range \citep{Kovetz2017,BernalKovetz2022}. In that sense, LIM simultaneously works as a cosmological observable and a tool to probe galaxy evolution, as the same data cube can capture both the clustering of matter and the astrophysical processes that regulate line emission.

The unique ability to constrain astrophysical and cosmological parameters is one of the main scientific attractions of LIM observations by current and upcoming experiments such as COMAP \citep{comap-science-2021}, SPHEREx \citep{SPHEREx-science-paper2018}, FYST \citep{CCAT-prime2021}, TIME \citep{Time-science-2014}, SPT-SLIM \citep{SPT-SLIM}, and many others. As the maps contain line emission signal from sources far below the detection threshold of individual sources, they carry information about the full population rather than only its bright tail. By combining multiple lines at multiple frequency slices, LIM surveys can reconstruct a three-dimensional representation of the universe and potentially constrain cosmological parameters alongside astrophysical parameters within one framework. For instance, [C\,{\sc ii}] emission at $z \gtrsim 6$ would probe metal-enriched gas in early galaxies at the EoR, while at lower $z$ it would trace ISM and star formation activities of more evolved galaxy populations \citep{Gong2012, Silva:2015, Pullen2018}. Therefore, jointly analyzing multiple emission lines, including their cross-correlations, from the same or different experiments can help break parameter degeneracies and improve constraints on astrophysical models, potentially shedding light on unresolved questions raised by complementary observations \citep{Sun2026LIMFASTIV}.

The problem related to statistical analysis is rich, as LIM maps are expected to be strongly non-Gaussian once nonlinear structure formation, shot noise from bright emitters, and stochastic astrophysical processes in galaxies are taken into account \citep{Ihle2019-VID}. The power spectrum is therefore widely used as a first natural step, but it is sufficient only for a Gaussian field. Higher-order summary statistics, such as bispectra and trispectra, can recover additional information, but they are computationally expensive for constraining parameters from real observations \citep{beane2018extracting, Majumdar2018}. It becomes cumbersome to model analytically in the presence of instrumental noise, beam smoothing, foreground contamination, and realistic survey geometry \citep{Lidztaylor-2016, Cheng:2016yvu}. Therefore, it remains unclear which analysis best recovers the information encoded in an intensity map. However, it is possible to test the usefulness and effectiveness of different summary statistics on the simulated LIM maps to answer this question.

Once intensity maps at different redshifts become available, the inference of astrophysical and cosmological parameters could be performed via simulation-based inference (SBI) \citep{Cranmer2020}. Field-level inference has the potential to utilize spatial information that is typically discarded when using summary statistics \citep{Ribli2019}. However, the posterior distributions returned by an SBI method must be investigated using different tests: posterior-mean accuracy (parameter recovery) should not be confused with posterior tightness (precision) or the empirical coverage of credible intervals \citep{Hermans2021}. Parameter recovery refers to how close a point estimate derived from the posterior distribution, such as the posterior mean, is to the true parameter value, whereas precision is related to the concentration of the posterior distribution. Therefore, a posterior could be precise, with its mass concentrated around its mean, yet that mean could be far from the true parameter value. When averaged across multiple simulated datasets, bias in parameter recovery refers to the systematic nonzero average difference between the recovered parameters and their true values. Posterior approximations can also have errors in dispersion: an under-dispersed posterior is too narrow relative to the target posterior, while an over-dispersed posterior is too broad. Errors in posterior location and dispersion can occur separately or together; hence point estimates can be accurate while posterior widths are not, and vice versa. We therefore assess parameter recovery alongside empirical coverage, simulation-based calibration (SBC), and tests of Accuracy with Random Points (TARP), which provide complementary diagnostics of errors in posterior location, dispersion, and shape \citep{Talts2018, Lemos2023}.

The SBI package uses simulated data to learn the posterior distribution---the range of model parameters consistent with the observations and their relative probabilities---without requiring an explicit analytic approximation to the likelihood of the observed maps \citep{Cranmer2020}. Such simulations are ideal for LIM as they naturally incorporate non-linear clustering, stochastic emission and nuisance parameter dependencies which are arduous to describe in a closed-form likelihood. Once one does not rely on the regime of analytic likelihoods, diagnostics become essential to gain confidence in the inferred posteriors. For example, simulation-based calibration (SBC) checks whether posterior estimates are statistically consistent with the values of known parameters across many simulated datasets \citep{Talts2018}. In this framework, parameters are drawn from the given prior and after that, mock observations are produced. At the next stage, the inferred posteriors are compared against the parameters used to generate them. 
We also consider a related diagnostic, empirical coverage, which quantifies in a set of repeated simulations the fraction of times that credible regions of a given probability contain the true values of the parameters. In addition, we apply tests of Accuracy with Random Points (TARP), a complementary diagnostic that considers the distances from randomly selected reference points in parameter space to evaluate the accuracy of the inferred posterior \citep{Lemos2023}. Taken together, they inform whether inferred uncertainties are accurate, beyond simply achieving credible parameter inferences.

SBI has previously been applied to simulated 21-cm intensity maps and power spectra to constrain parameters related to reionization \citep{Zhao2022,Prelogovic2023}, and to [C\,II] and [O\,III] intensity-mapping statistics to infer the physics of galaxy formation at high redshifts \citep{Sun2026LIMFASTIV}. Recent studies have also performed inference from intensity maps using higher-order summary statistics and field-level analysis \citep{Moriwaki2020, Gorbatchev2026, Scelfo2026}. In our work, we ask \emph{what and how much we gain by moving from standard summary statistics to field-level analysis, and how reliable the resulting posteriors are in the presence of random instrumental noise.} We develop \texttt{LIMference} to address that question. \texttt{LIMference} is an end-to-end pipeline within a shared training, calibration, and validation framework which could be applied to map-level analysis.

The broader objective of LIM inference is to link the measured line intensities to the physical processes that dictate the formation and evolution of galaxies, while jointly constraining cosmological parameters. Pursuing this goal will require astrophysical models that link halo mass accretion rates to the gas and stellar properties of galaxies, encompassing star formation and stellar feedback, metal enrichment, and the properties of the interstellar medium. Semi-analytic galaxy formation models and hydrodynamical simulations provide physically motivated frameworks for developing such connections \citep{somervilledave2015}. However, their additional complexity also introduces a wider range of dependencies among the parameters and sources of stochasticity that an inference framework must accommodate. Our study has deliberately been an idealized proof-of-concept toward that broader aim. We adopt a low-dimensional prescription for line emission to compare the information retained by different LIM datasets and to examine the accuracy and calibration of the resulting SBI posteriors within a controlled setting. This work sets the stage for future applications to more physically motivated astrophysical models and, ultimately, for the joint inference of cosmology and galaxy formation physics.

The parameter vector consists of two cosmological parameters, $(\sigma_8,\Omega_m)$, and two astrophysical parameters, $(a_{\rm off},b_{\rm off})$. Here, $\sigma_8$ is the root-mean-square (rms) amplitude of linear matter density fluctuations at $z=0$, smoothed within spheres of radius $8\,h^{-1}\,\mathrm{Mpc}$, where $h=H_0/(100\,\mathrm{km\,s^{-1}\,Mpc^{-1}})$. The parameter $\Omega_m$ is the present-day matter density in units of the critical density. The astrophysical parameters $a_{\rm off}$ and $b_{\rm off}$ govern the normalization and slope, respectively, of the log-linear relation between star formation rate (SFR) and line luminosity used in our simulation suite.

We compare four types of constraints in this work: the power spectrum, the PDF of pixel intensities, the joint power spectrum + PDF, and the intensity field itself. For field-level inference, we analyze two convolutional neural
network architectures: a vanilla convolutional neural network (V-CNN; \citealt{Lecun1998}) and a residual network (ResNet; \citealt{he2016deep}). All were trained using the same class of NPE and tested on the same sets of simulations. Furthermore, we emphasize that this paper presents a methodological comparison in a general way rather than a specific analysis for any particular LIM survey. Our central result shows that field-level inference, especially with a ResNet architecture, substantially provides narrower posterior credible intervals on parameters than the summary statistic. However, lower posterior-mean errors do not automatically imply calibrated posterior uncertainties. Even when empirical coverage and TARP look reasonable, the SBC diagnostic reveals a residual calibration problem concentrated in one astrophysical parameter. This result is scientifically important as it points out that the posterior validation in LIM cannot be solved simply by moving to a more sophisticated analysis.

The paper is organized as follows. In Section~\ref{sec:sim_data}, we describe the simulation framework and how we produced the mock data for training and validation purposes. Section~\ref{sec:limference} describes the \texttt{LIMference} code used in this work, including the inference backend, preprocessing of LIM maps, field embeddings, and post-hoc calibration strategies. Section~\ref{sec:diagnostics} defines diagnostic strategies, including posterior calibration, SBC and TARP. In Section~\ref{sec:results}, we present the main results, including pooled true-versus-predicted trends, calibration results using TARP, rank statistics, parameter-level summaries, and an illustrative posterior representation. Finally, Section~\ref{sec:discussion} discusses what these results imply for the current and future LIM experiments, including where field-level gains appear robust and where calibration remains incomplete. We present our conclusion in Section~\ref{sec:conclusions}. We assume a flat $\Lambda$CDM cosmology with parameters fixed to values consistent with the Planck TT, TE, EE+lowE+lensing analysis throughout this work
\citep{P18:main}.

\section{Simulation Suite and Data Products}
\label{sec:sim_data}
We produce a suite of mock LIM observations to perform cosmological inference from those maps and their summary statistics. Our forward model first produces halo catalogs by varying cosmological parameters. Next, we use a parametric prescription for assigning line emission to halos, which allows us to explore the degeneracies between cosmological and astrophysical parameters. From each realization, we retain the intensity map and derive its power spectrum and pixel intensity probability distribution function and generate matched data products for a controlled comparison of field-level and summary-statistic data. In this section, we describe the simulation setup, the modeling of the LIM signal and the data products and validation techniques used throughout the analysis.

\subsection{Forward model and parameterization}

We build the halo catalogs at the redshifts of interest by adopting approximate N-body simulations using the Nbodykit package \footnote{\href{https://nbodykit.readthedocs.io/en/latest/}{https://nbodykit.readthedocs.io/en/latest/}} \citep{nbodykit}. We generate the dark matter particle distributions using the FastPM approximate particle-mesh N-body solver \citep{Fastpm}. Such an approach helps us to reduce the computational cost and makes it suitable for analyses with multiple realizations for varying astrophysical assumptions and parameters of interest. We generate around $\sim 8000$ simulations at $z\sim 3.4$ in a cubic box with comoving volume $(80\,{\rm Mpc}/h)^3$.  The density field is sampled on $N_{\rm grid}=512$ with each cell size about 0.156 Mpc/$h$ and the dark matter particle mass of about $3.4\times10^8 \,M_\odot/h$, for fiducial cosmological parameters. A friends-of-friends (FoF) finder with linking length $b=0.2$ is used for identifying the halos with their virial masses \citep{Davis1985-fof}. Halos above masses $M_{\rm halo} \gtrsim 10^{10}\,M_\odot/h$ are resolved by this setup. After that, these halo catalogs are used to determine the LIM signal. We use the LIMpy package to paint line emission on identified halos based on different choices of star formation rate (SFR) prescription and scaling relations between line luminosity and SFR. LIMpy provides several built-in SFR models like Fonseca16 \citep{Fonseca2017}, Silva15 \citep{Silva:2015}, TNG100 \citep{TNG-gal, TNG-gen}, TNG300, and Behroozi19 \citep{Behroozi2019}; see \citealt{limpy} for details. We use the Behroozi19 model for constructing the LIM maps as our fiducial prescription \citep{Behroozi2019}. This prescription is based on UniverseMachine, an empirical model that connects star formation rates to the depth of the gravitational potentials of their host halos, their assembly histories, and redshift. Its parameters are constrained by observations of galaxy populations, including stellar mass functions, star formation rates, and galaxy clustering across cosmic time \citep{Behroozi2019}.

FastPM has been benchmarked against high-resolution TreePM simulations using the halo mass function, matter and halo power spectra, and cross-correlation statistics \citep{Fastpm}. For instance, \citet{Fastpm} find agreement at $\sim$10\% in the halo mass function at $z=0$ in their tests for runs with more than 10 time steps. Their results depend on numerical configurations and do not directly translate into the fidelity of our simulation suite at $z\simeq3.4$. A direct comparison of our halo catalogs with matched high-resolution $N$-body simulations is beyond the scope of the current paper. FastPM instead represents a useful forward modeling tool for a simple proof-of-concept comparison of LIM inference approaches. Our posterior-validation tests assess inference within this adopted forward model and do not validate the underlying halo population.

 \begin{figure*}[ht]
\centering
\includegraphics[width=\textwidth]{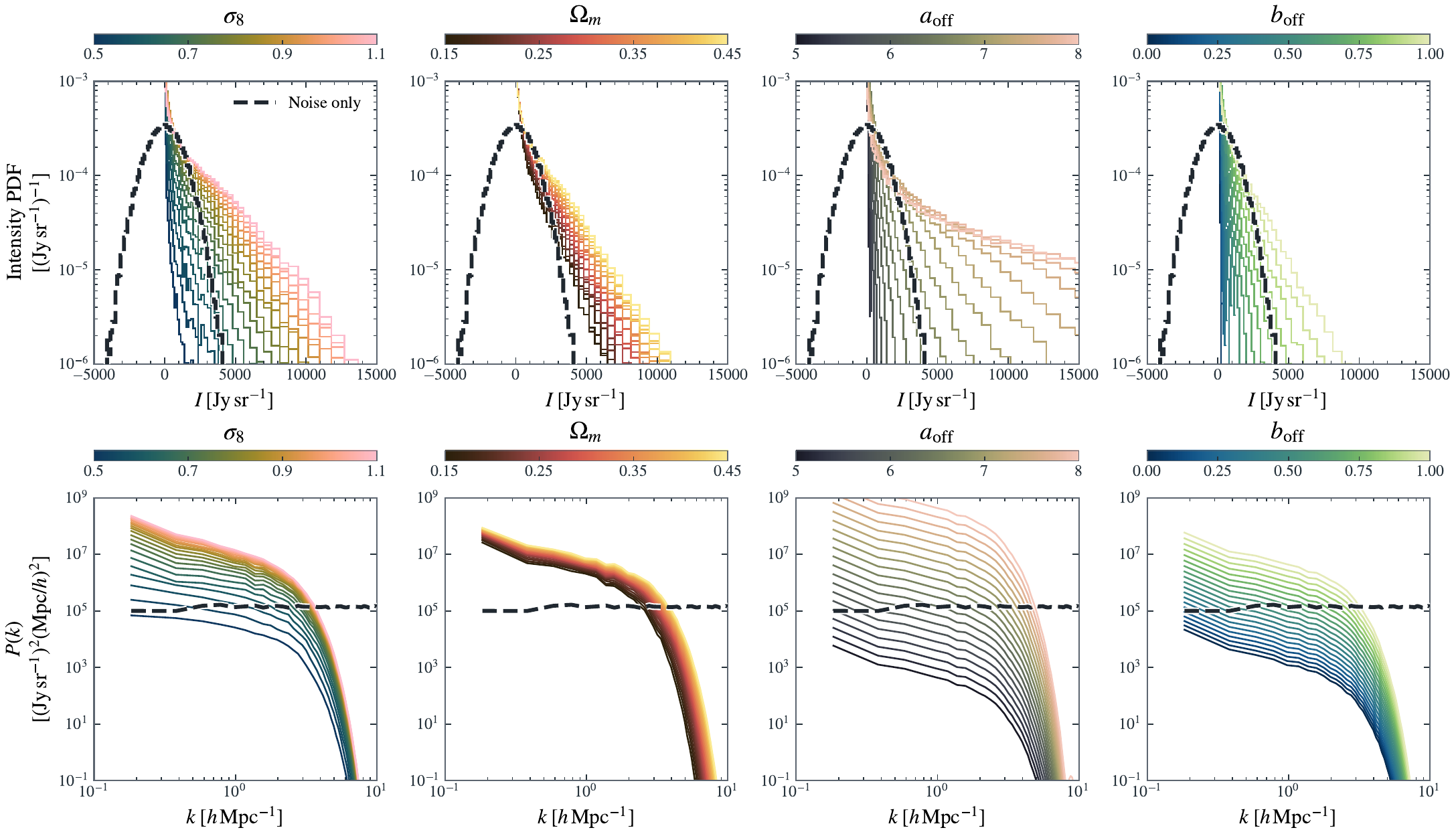}
\caption{
Response of the LIM one-point and two-point statistics to variations in selected parameters of interest.
The top row shows the pixel-intensity PDF of the 2D intensity maps, while the bottom row shows the corresponding power spectrum, for realizations with varying $\sigma_8$, $\Omega_m$, $a_{\rm off}$, and $b_{\rm off}$, as indicated by the color bars. The black dashed curve in each panel shows the corresponding statistic for noise alone with $\sigma_{\rm pix}=1200\,\mathrm{Jy\,sr^{-1}}$, for reference. Each of these parameters can be varied, leading to changes in the shape of the intensity PDF and changes in the amplitude and scale-dependence of the power spectrum. Each parameter has a distinct response, and these differences in sensitivity suggest that we should use the PDF and the power spectrum jointly as summary statistics for inference.
}
\label{fig:lim_ps_pdf}
\end{figure*}

For each simulation, we project the emission from the galaxy population onto a two-dimensional intensity map using the flat-sky approximation. The luminosity of a particular line \(L_{\rm line}\) is associated with each source, which is later converted into a contribution to specific intensity \(I_\nu\) in the map.

This conversion technique can be expressed as \citep{limpy}
\begin{equation}
I_\nu \propto
\frac{L_{\rm line}}
{4\pi D_L^2\,\Delta \nu\,\Omega_{\rm pix}},
\end{equation}\label{eq:i_nu_l_line}

where \(D_L\) is the luminosity distance, \(\Delta \nu\) the bandwidth of the channel for which the map is reconstructed, and \(\Omega_{\rm pix}\) the solid angle of a pixel in the LIM map. This projection is an important step as it establishes the direct connection between the astrophysical and cosmological parameters of the model. The line luminosity \(L_{\rm line}\) depends on astrophysical parameters, whereas the conversion from luminosity to intensity has the factor \(D_L^{-2}\), which depends on the cosmological parameters in the $\Lambda CDM$ framework. Therefore, every realization of a mock LIM map is synthesized from a four-dimensional parameter model as described before.

The astrophysical impact on the LIM signal is modeled in the form of a specific luminosity-SFR relation as a function of star formation rate in galaxies, which can be written as \citep{DeLooze:2014}
 \begin{equation} 
 \log_{10}\!\left(\frac{L_{\rm line}}{L_\odot}\right) = a_{\rm off} + b_{\rm off} \log_{10}\!\left(\frac{\mathrm{SFR}}{M_\odot\,{\rm yr}^{-1}}\right), \label{eq:linesfr_relation} 
 \end{equation}
 
 where \(a_{\rm off}\) and \(b_{\rm off}\) are free parameters which define the amplitude and the slope of the log-linear relation between line luminosity and SFR. We have deliberately chosen this particular parameterization for this purpose. It is general enough to encompass the degeneracies among astrophysical and cosmological parameters in the simulated observables, but also sufficiently low-dimensional and physically motivated to provide insight into where SBI could be useful in disentangling the degeneracy between these parameters. In this paper we will therefore treat \(a_{\rm off}\) and \(b_{\rm off}\) as parameters that effectively rescale the galaxy emissivity, rather than attempt to cover the full parameter space of physical parameters that would correspond to different galaxy formation models.

\subsection{Simulated Data Products}
The entire simulation suite consists of 8000 independent realizations of the LIM signal. For each parameter setting \(\boldsymbol{\theta}\), we keep not only the parameter entry, but also the matching field-level intensity map, power spectrum, PDF, and concatenated PS+PDF. Therefore, the parameter array, the field-level maps, and all derived summary statistics are perfectly matched over the entire simulation bank. Such matching is required for the comparison we make in this paper, as all our inference methods will be applied to and assessed on the same simulations (albeit in different forms). Specifically, the simulation bank is designed to facilitate inference tests, in which multiple inference ``pipelines'' are provided with the same underlying simulated realizations, but with different input data represented in the package. For our purposes, the realizations in the bank are split into training, calibration and validation sets.

We define the simulated LIM intensity field as \(I(\mathbf{x})\), and hence the mean intensity over the area \(A\) of the map is
\begin{equation}
    \bar{I} \equiv \frac{1}{A}\int_A I(\mathbf{x})\,d^2\mathbf{x}
\end{equation}
Next, we define the fluctuation in the intensity field as
\begin{equation}
    \delta_I(\mathbf{x}) \equiv I(\mathbf{x}) - \bar{I}.
\end{equation}

The Fourier transform of the field can be written as 
\begin{equation}
    \tilde{\delta}_I(\mathbf{k}) =
    \int_A \delta_I(\mathbf{x})\,e^{-i\mathbf{k}\cdot\mathbf{x}}\,d^2\mathbf{x},
\end{equation}
from which the LIM power spectrum is defined through
\begin{equation}
    \langle \tilde{\delta}_I(\mathbf{k})\,\tilde{\delta}_I^*(\mathbf{k}') \rangle
    =
    (2\pi)^2 \delta_D^{(2)}(\mathbf{k}-\mathbf{k}')\,P_I(k),
\end{equation}
where \(\delta_D^{(2)}\) is the two-dimensional Dirac delta function, and \(P_I(k)\) is the isotropically averaged power spectrum. In practice, we estimate $P_I(k)$ by averaging the power over Fourier modes within annular bins of $k = |\mathbf{k}|$. A further one-point statistic that we measure is the PDF. Denoting the intensity in pixel \(p\) by \(I_p\), the PDF can be written as
\begin{equation}
    \mathcal{P}(I) =
    \frac{1}{N_{\rm pix}}
    \sum_{p=1}^{N_{\rm pix}}
    \delta_D(I-I_p),
\end{equation}
where \(N_{\rm pix}\) is the total number of pixels in the map. In practice it will be estimated as a normalized histogram of pixel intensities, for a chosen number of bins.

\begin{figure*}
    \centering
    \includegraphics[width=0.9\textwidth]{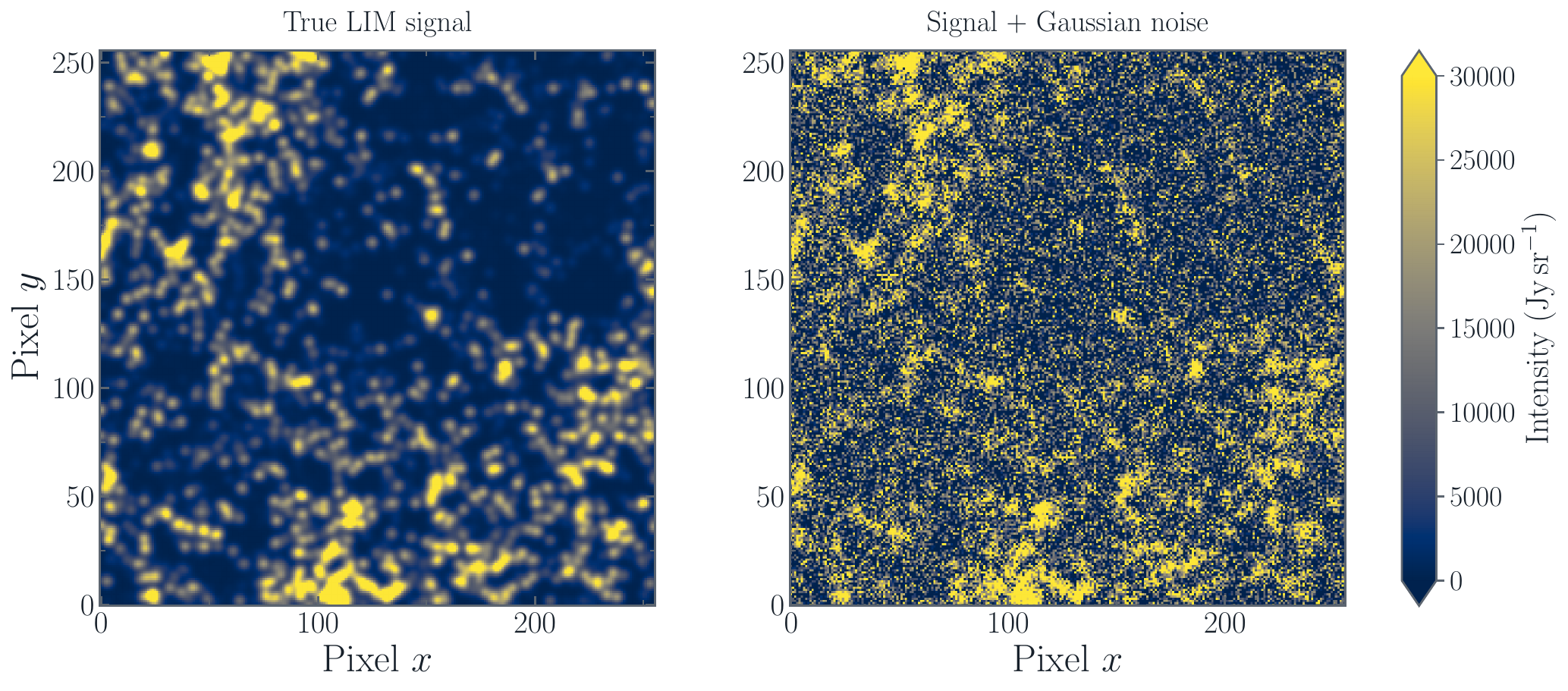}
    \caption{
    Example line-intensity maps for a simulation close to the fiducial parameter choice. 
    The left panel shows the underlying LIM signal, while the right panel shows the same realization after adding Gaussian noise with amplitude $\sigma_{\rm pix} = 1.5 \times 10^{4}\,\mathrm{Jy\,sr^{-1}}$. 
    The noise in this example demonstrates how the signal from the field can be swamped by instrumental noise, underscoring the importance of having an inference method that is robust to low signal-to-noise ratio.
    }
    \label{fig:lim_map_noise}
\end{figure*}

The data products that we use in this work are the realizations of intensity maps to perform field-level inference. Our maps retain information about large-scale clustering, small-scale source structure, rare bright sources, and the non-Gaussian morphology of the intensity field. Thus, in a sense, the field-level representation is the least compressed data product considered in this work. From each field-level intensity map, we construct the two classes of summary statistics. The first one is the power spectrum (PS), which tracks the two-point clustering of the intensity as a function of angular or spatial scale. The power spectrum encodes the information of the amplitude and scale-dependence of fluctuations, but loses information in the phase of these fluctuations, and therefore does not retain the full geometric and higher-order structure of the map. The second is the PDF, which measures the one-point statistics by modeling the distribution of intensities across the map. The PDF thus is sensitive to non-Gaussian and bright-end structure of the histogram, but does not track explicit spatial correlation structure in the map \citep{breysse2017pdf, sato2022analytical}. In addition to considering these two summaries in isolation, we also examine a combined PS+PDF summary. A combined summary is designed to extract information in the intensity maps via simultaneous compression through one- and two-point statistics.

Figure~\ref{fig:lim_ps_pdf} shows how both the PDF and LIM power spectrum change with the underlying parameters. Although the changes affect different aspects of the two summary statistics, changing the parameters $\sigma_8$, $\Omega_m$ and $a_{\rm off}$ will influence the high-intensity tail and clustering amplitude and shape. In general, increasing the parameters will lead to brighter maps and increased large-scale power; however, increasing different parameters will affect the one-point and two-point statistics differently. This indicates that the information contained within the PDF and power spectrum is somewhat complementary and therefore combining them provides more useful information for degeneracy breaking than just using one of the summary statistics.

In Figure~\ref{fig:lim_map_noise} we show the LIM maps for the fiducial values of the parameters. When there is no noise added, you can see clear structures in the LIM field where there are clustered high-intensity regions and a low surface brightness component. However when we add noise to the field (of amplitude $\sigma_{\rm pix} = 1.5 \times 10^{4}~{\rm Jy\,sr^{-1}}$), much of the low surface brightness component is lost. We are left with a field that has high small-scale power. This means only the high-contrast structures are easy to identify. Much of the cosmological and astrophysical information is hidden in subtleties in the data. This demonstrates the need for quantitative methods in LIM analyses.

\subsection{Train/Test splits and reference realization}

To ensure we are obtaining reliable results we do not use a single train/test split of the simulations. Instead, we take a random seed, shuffle all 8000 simulations and randomly split them into 6000 training and 500 test. The training set is used to train our posterior estimator. The test set is used to calibrate our posterior after training. In our published setup, we have split the test set into different subsets for posterior calibration, SBC and TARP. We use 500 simulations for posterior calibration, 300 simulations for SBC and 500 simulations for TARP. We generate 10,000 posterior draws per held-out map. This provides sufficient coverage to calculate the empirical coverage, SBC and TARP quantities described below but does not become too computationally intensive.

As the results from simulation-based inference can be highly sensitive to the train/test splits, we run the full training, calibration and testing procedure 5 times using different random seeds. This ensures all of our results are based on multiple realizations of the inference problem. This is important scientifically as it can tell us if we are seeing real differences between the methods or just differences due to training with a particular training set. We also track one particular realization to plot example posterior samples. We look through the simulations to find a map that has similar parameter values to the fiducial values of $(\sigma_8,\Omega_m,a_{\rm off},b_{\rm off}) \approx (0.811,0.315,6.99,0.99)$ \citep{P18:main, DeLooze:2014}. We find a map with true parameter values of (0.8397, 0.3041, 7.3738, 1.0919). This is not used for anything other than showing example posteriors and examples from the map domain.

\section{LIMference}\label{sec:limference}

In this section, we describe \texttt{LIMference}, an end-to-end simulation-based inference package that performs and compares summary-statistic and field-level analyses of LIM data within one unified and reproducible framework. We built \texttt{LIMference} on the \texttt{sbi} toolkit \citep{Tejero-Cantero2020} and PyTorch \citep{Paszke2019}, and we designed it so that all inference methods share the same simulation bank, splits, calibration, and diagnostic machinery. The \texttt{LIMference} package was designed with several goals in mind. First, we wanted to maintain consistency in analysis methodology across data representations. To this end, \texttt{LIMference} applies the same sequence of preprocessing, posterior training, post-hoc calibration, and held-out evaluation steps to aligned simulations in either maps or summary statistics. This allows the PS, PDF, PS+PDF, and field-level NN methods to be compared on an equal footing, with any differences in performance attributable to the relative information content of the LIM data representations. A secondary goal was to support the reuse of posterior output products. The package saves not just the posterior samples, means, and (credible) interval estimates, but also the SBC rank and TARP output, along with the held-out inputs and a machine-readable list of results. These output products can be pooled over constraint types and random seeds and reused for posterior plot generation and diagnostics without requiring retraining. Such a split between costly training and cheaper, posterior-analysis steps is useful for large, multi-seed training campaigns. Lastly, we consider posterior validation to be an integral part of analysis and, beyond classical error metrics (e.g. RMSE, MAE), the package computes and reports empirical coverage, SBC, and TARP results, and per-method report tables, for assessing both the LIM data representation constraints and posterior calibration.

Statistical inference in this paper is performed using neural posterior
estimation \citep[NPE;][]{Papamakarios2016, Greenberg2019} with
\texttt{sbi}\footnote{\url{https://github.com/sbi-dev/sbi}}
\citep{Tejero-Cantero2020}. The neural spline flow (NSF) \citep{durkan2019neural} density estimator is used for all analyses with the default settings. We adopt a box prior with bounds in each dimension given by the corresponding minima and maxima of the training set. We use the following training regime in this work:

\begin{itemize}
    \item We train for up to 1000 epochs, reserving 10\% of the training
samples for validation and using a learning rate of
$5 \times 10^{-4}$. Training stops early if the validation score
does not improve for 20 consecutive epochs.
    \item Summary statistics models are trained with a batch size of 100.
    \item Field-level models are trained with a batch size of 32.
\end{itemize}

For each map, an asinh compression is applied, and a standardization is computed from the training subset only. This pre-processing step is necessary due to the high dynamic range of the untransformed fields, which otherwise would lead to instabilities during optimization. The processed maps are then fed to the neural embedding networks.

We consider two convolutional neural network architectures for field-level inference: a vanilla CNN (V-CNN) and a residual network (ResNet). We train each network separately to extract features from the intensity maps that are used to condition the neural posterior estimator. The V-CNN applies a stack of convolutional layers with group normalization \citep{wu2018group} and SiLU activations, reducing the spatial dimensions at each stage. It then uses adaptive average pooling to produce a $4\times4$ grid of features that are passed through fully connected layers. The ResNet uses residual blocks with skip connections that allow information to bypass one or more layers \citep{he2016deep}. Both CNNs operate on the same set of transformed maps and are coupled with neural posterior estimators from the same family.

We also investigate whether post-processing adjustments can improve the calibration of the estimated posteriors. These adjustments are fitted on a held-out set of simulated maps with known true parameter values to correct systematic miscalibration in the estimated credible intervals, such that their empirical coverage more closely matches their nominal probability levels. This post-hoc recalibration procedure~\citep[see, e.g.,][]{Kuleshov2018} is distinct from diagnostic tests such as simulation-based calibration~\citep{Talts2018}, which assess the calibration of the estimated posteriors without modifying them.

We compare four calibration options:
\begin{enumerate}
\item \textit{No calibration:}
Posterior samples are used directly as obtained from the trained neural posterior estimator.

\item \textit{Scalar temperature calibration:}
We estimate a separate shift for each parameter and apply a single scaling factor to the deviations of the posterior samples from their respective means \citep{guo2017calibration}. The shifts are estimated as the median differences between the true parameter values and the corresponding posterior means across the calibration set. The optimal scaling factor is determined using a combination of empirical coverage and posterior rank information.

\item \textit{Diagonal temperature calibration:}
We fit a separate shift and scaling factor for each parameter, allowing the posterior uncertainties to be rescaled independently for different parameters.

\item \textit{Automatic calibration selection:}
We automatically select the most appropriate calibration scheme from a set of candidate methods, including the uncalibrated posterior, the two calibration schemes described above, and additional transformations of the marginal posterior distributions. The selection is based on a combined metric incorporating the empirical distribution of posterior ranks, empirical coverage, and TARP diagnostics, where available, evaluated on the calibration set.
\end{enumerate}

The terms ``scalar'' and ``diagonal'' refer to the number of scale factors.
Their performance is subsequently assessed by using a separate test set.  In the following multi-seed analysis, we use scalar temperature calibration, which provides the best overall performance in terms of posterior sharpness, empirical coverage, TARP, and SBC for the field-level ResNet. Calibration is performed on simulations separate from those used for the parameter recovery and TARP results presented in this article. For each parameter, we first shift the posterior by the median difference between the true parameter value and the posterior mean across the calibration simulations. We then rescale the posterior samples around their shifted means by a common factor $s$, which we optimize. The objective function comprises weighted squared deviations of the empirical coverage from the nominal 68, 90, and 95 percent levels, together with weighted squared deviations of the means and standard deviations of the posterior-rank fractions from their expected values under a uniform distribution. Undercoverage is weighted three times as heavily as overcoverage, and the 68 and 95 percent coverage terms are each weighted three times as heavily as the 90 percent term. The optimization is performed in log-space over the range $s \in [0.35,8]$, with a weak regularization term favoring $s=1$. We recognize that our calibration results are of scientific interest in their own right. A broader raw posterior with good, if not perfect, coverage may be preferable to a narrower raw posterior that systematically undercovers. Likewise, a more flexible calibration procedure may not always be preferable if, for example, it improves one diagnostic while degrading another. We have therefore set ourselves the dual aim of optimizing the post-processing procedure and understanding how posterior errors vary with the choice of data representation.

\section{Diagnostic Framework}
\label{sec:diagnostics}

The main aim of the present work is thus twofold: to assess the constraining power of the different LIM data representations and to establish whether the resulting posteriors are statistically reliable for parameter estimation. The latter is relevant for simulation-based inference, since a posterior can produce accurate point estimates of the true parameter values but it can also be miscalibrated in shape or width, with the degree of miscalibration varying across parameter space. For this reason, we combine the usual diagnostics for parameter recovery with tests of posterior calibration and analyses of the parameter-dependent behavior of the residuals.

For each held-out realization, we calculate posterior means together with 68\%, 90\%, and 95\% central credible intervals. We then evaluate the mean absolute error (MAE) and root-mean-square error (RMSE) associated with the posterior means and compare the empirical fraction of times that the credible intervals enclose the true parameter values used to generate the LIM maps with their nominal coverage \citep{Hermans2021}. While useful for assessing the performance of a method, these statistics do not provide sufficient information to determine whether the inferred posteriors are well calibrated. It is possible for a posterior to achieve good marginal coverage for each parameter yet remain miscalibrated in certain regions of parameter space. This possibility is particularly relevant for non-Gaussian signals such as LIM.

To further probe posterior calibration, we apply simulation-based calibration (SBC; \citealt{Talts2018}). SBC checks whether the rank of the true parameter value among samples drawn from the posterior is uniformly distributed across multiple realizations generated from the prior and the simulator. For each seed, we apply SBC to the 300 held-out realizations used for the recovery of parameters. For each parameter and inference method, we consider both the SBC rank histogram and its corresponding $p$-value. Given the five different train/test splits, we focus on parameters for which departures from uniformity in the rank histograms persist across multiple seeds, rather than solely on isolated low $p$-values that may arise from fluctuations due to the finite sample size.

As a complementary diagnostic to SBC, we perform Tests of Accuracy with Random Points (TARP) \citep{Lemos2023} to assess multivariate posterior calibration by comparing empirical and nominal coverage at different credibility levels using randomly selected reference points in parameter space. We perform TARP on 500 held-out realizations per seed and report both the TARP $p$-value and the mean TARP residual, $\langle\Delta\rangle$.  The distinction between TARP and SBC is particularly relevant to our LIM analysis, as TARP may show no significant departure from nominal coverage even when SBC reveals miscalibration in individual parameters, and vice versa. We therefore consider the two tests together to be sure the posterior we get is well calibrated. Finally, we plot the true versus predicted parameter values, grouped into tertiles based on the values of the astrophysical parameters, and the parameter recovery residuals as a function of the underlying parameter values. Such analyses may reveal systematic trends in parameter recovery that are obscured when averaging over the entire validation set. This may be particularly important for LIM, where the non-Gaussianity of the intensity field, and consequently the shape of its likelihood, depends on the underlying astrophysical parameters.

Taken together, the diagnostics that we have described each address one of three distinct issues: how accurately a method estimates parameters, how reliably it estimates their uncertainties, and how systematically any residual errors are distributed among parameters or parameter-space regions.  Such a multifaceted approach may be especially directly relevant to the LIM observations, where the more general inference methods employed in that analysis can lead to, potentially, quite tight constraints on certain parameters, for which it is always crucial to assess the calibration of the posterior.

\begin{figure*}[t]
    \centering    \includegraphics[width=0.9\textwidth]{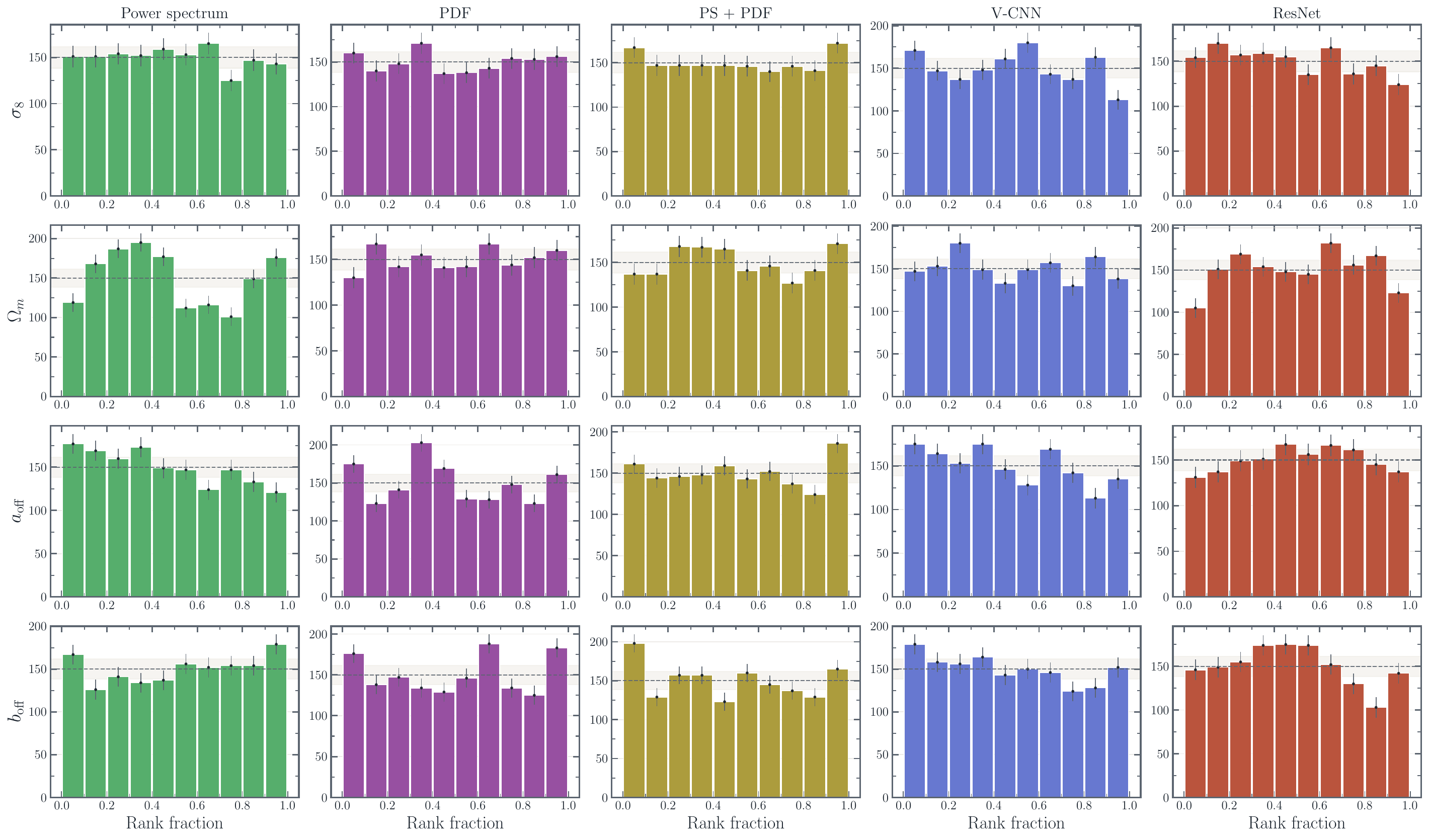}
    \caption{Pooled SBC rank histograms across all five seeds. The dashed line indicates the expectation for a perfectly calibrated posterior. The field-level ResNet histograms are much improved relative to the raw runs, but residual non-uniformity remains, especially in the astrophysical sector.}
    \label{fig:sbc}
\end{figure*}

We now apply the multi-seed validation framework described above to evaluate the five inference methods. Because all methods are trained and tested on the same sets of simulations, we can directly compare the amount of information extracted from the different LIM data representations. Our goal is to determine which method yields the most \emph{statistically reliable} posterior distributions, as assessed through parameter recovery, empirical coverage, SBC, and TARP. We find that, within our simplified four-parameter simulation model, the field-level ResNet achieves the lowest aggregate MAE of the posterior means, corresponding to a reduction of approximately 36\% relative to the combined PS+PDF analysis (Table~\ref{tab:multiseed}). The gains are parameter-dependent. The ResNet achieves a lower MAE than the combined summaries for three of the four parameters ($\sigma_8$, $a_{\rm off}$, and $b_{\rm off}$), while the combined summaries achieve a slightly lower MAE for $\Omega_m$ (Table~\ref{tab:paramsummary}). Despite improving overall parameter recovery, the field-level ResNet does not necessarily yield well-calibrated uncertainties for all parameters. Even after scalar temperature calibration, SBC reveals departures from uniformity in the rank distributions, most consistently for $b_{\rm off}$ (Figure~\ref{fig:sbc}).

\begin{figure*}[t]
    \centering
    \includegraphics[width=\textwidth]{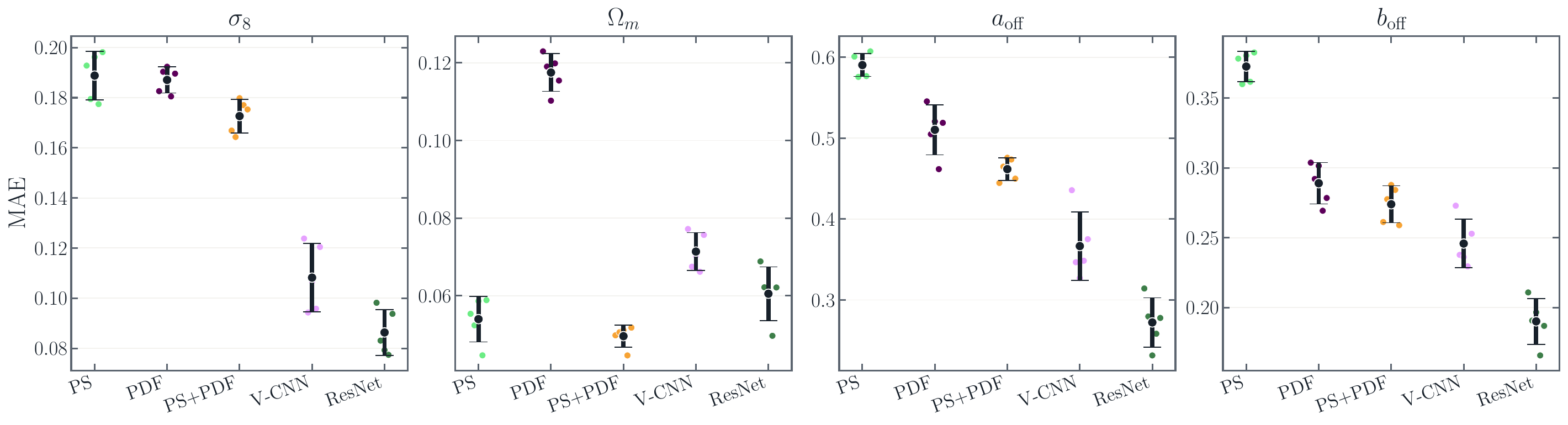}
    \caption{
        Mean absolute error (MAE) for each parameter across the five independent train/test seeds for the five inference methods.
        Colored points show the results for individual settings of a seed, while the black points and error bars denote the mean and seed-to-seed standard deviation.
        The field-level ResNet yields the lowest overall error, with the largest gains appearing in $\sigma_8$, $a_{\rm off}$, and $b_{\rm off}$.
    }
    \label{fig:mae_method}
\end{figure*}

\begin{figure}[t]
    \centering
    \includegraphics[width=\columnwidth]{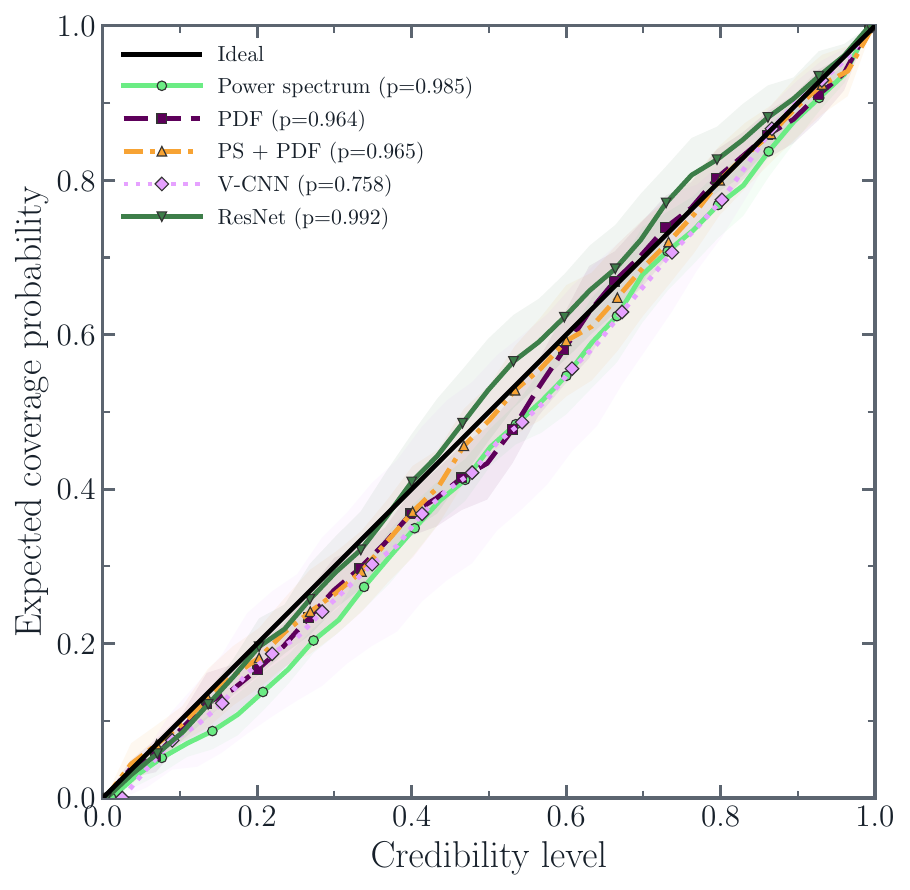}
    \caption{Pooled multi-seed TARP curves. The field-level ResNet stays closest to the diagonal in aggregate and has the highest mean TARP $p$-value, indicating that scalar temperature calibration stabilizes the posterior globally.}
    \label{fig:tarp}
\end{figure}

\section{Results}
\label{sec:results}

The power spectrum contains merely the isotropic-averaged information of the two-point correlation function, whereas the PDF contains only the one-point intensity distribution. The joint PS+PDF representation combines two different but still very much condensed views of the map and can be seen as improving on PS or PDF separately. Field-level analyses, however, continue to have direct access to the map morphology, phase, and the configuration of bright structures (along with higher-order non-Gaussian structure that will be lost upon compression into summary statistics for field collapse methods). Thus, the better performance of the field-level methods is direct evidence that these additional map-domain structures encode meaningful parameter information.

\begin{figure*}[t]
\centering
\includegraphics[width=\textwidth]{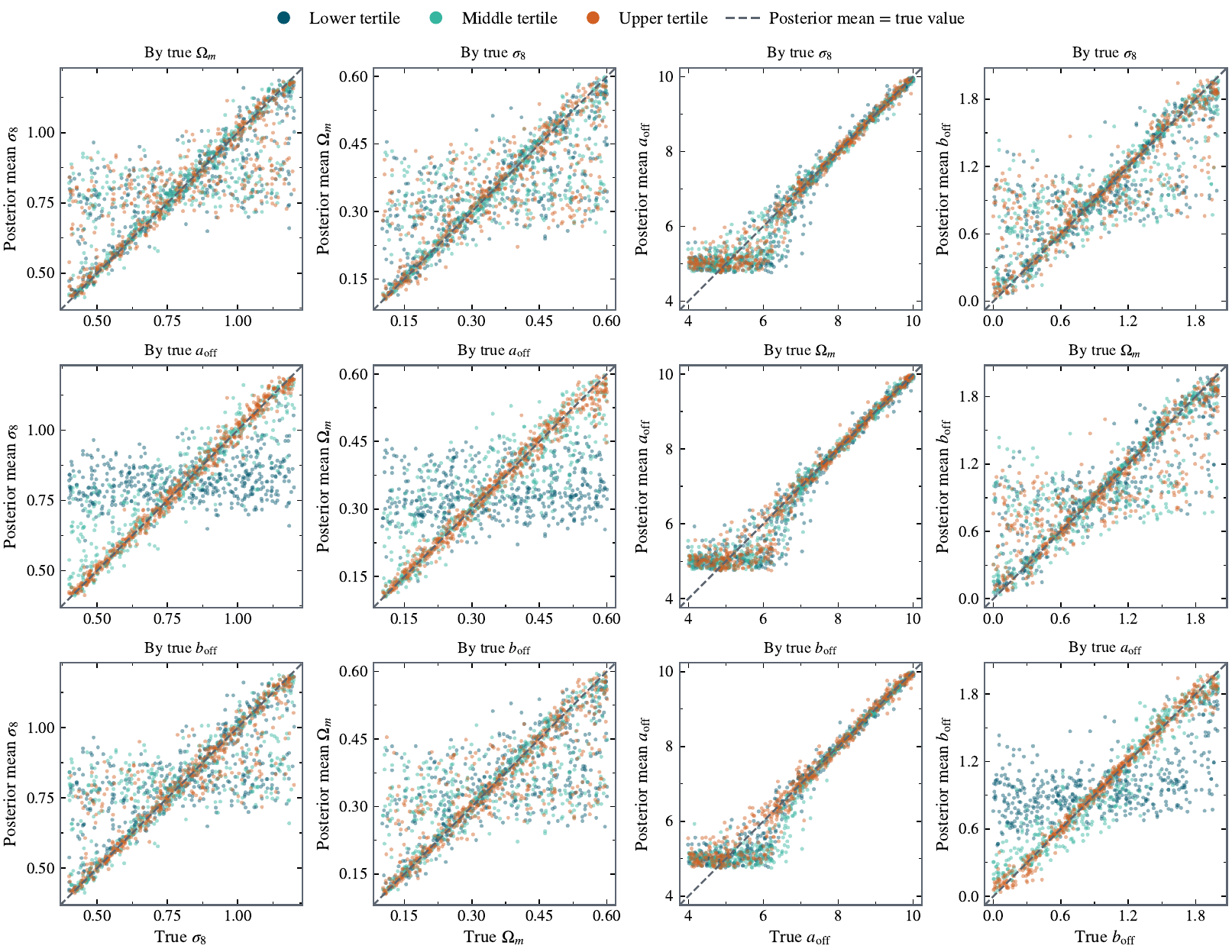}
\caption{Conditional true-versus-predicted parameter relations for the field-level ResNet, pooled across all five seeds. The colors indicate the lower, middle, and upper tertiles of the conditioning parameters. Most realizations follow the one-to-one line, except those in the lower
tertile of $a_{\rm off}$, which cluster near the prior mean.}
\label{fig:cond}
\end{figure*}

\begin{figure*}[t]
\centering
\includegraphics[width=0.95\textwidth]{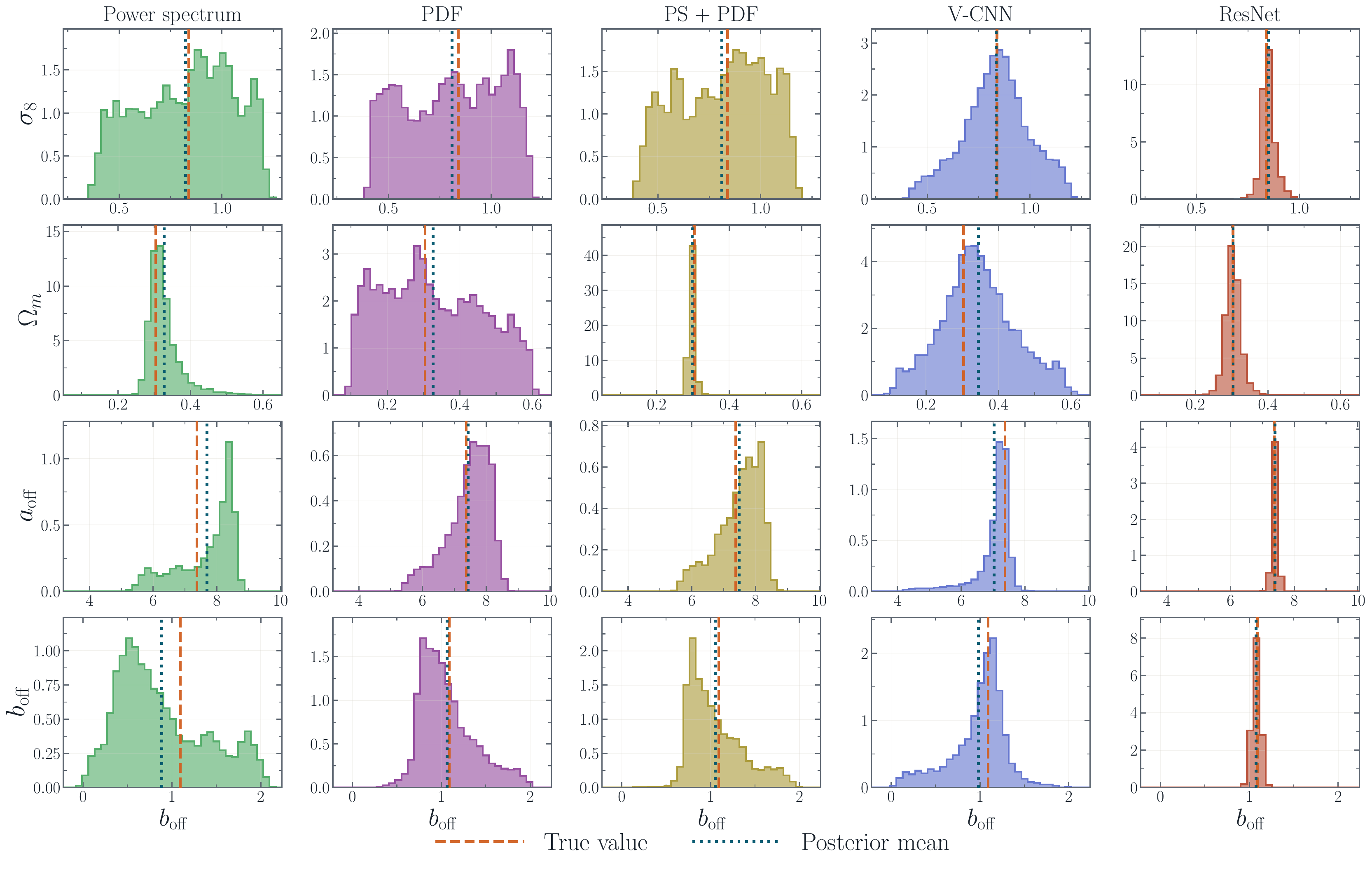}
\caption{Pooled marginal posterior distributions for the illustrative realization corresponding to row 1557 of the simulation bank. Vertical dashed red lines indicate the true parameter values, and dotted blue lines indicate the posterior means. For this realization, ResNet yields a narrower posterior for $\sigma_8$ than the summary-statistic configurations, whereas PS+PDF produces a narrower posterior for $\Omega_m$.}
\label{fig:posterior}
\end{figure*}

We study the robustness of our findings by repeating the analysis with different random seeds while keeping all other settings unchanged. Across the five train/test splits, the field-level ResNet achieves the lowest aggregate MAE of the posterior means among all five inference methods (Table~\ref{tab:multiseed}). This is especially relevant given that the performance of simulation-based inference can depend on the choice of training data, particularly when the simulation bank is limited, and the maps we used for parameter inference are noisy and highly non-Gaussian. The fact that the ResNet provides lower errors for each of the seeds considered suggests that its superior performance is unlikely to arise solely from a particularly favorable split of the simulation bank. This finding is consistent with the possibility that the ResNet extracts information from the intensity maps that is not retained by the summary statistics.

We also report in Table~\ref{tab:multiseed} the calibration metrics, which complement the parameter recovery statistics and enable us to assess the reliability of the inferred posterior uncertainties for each of the five inference methods. The field-level ResNet achieves the lowest aggregate MAE of the posterior means. Its mean empirical coverage for the 95\% credible intervals is $0.951 \pm 0.016$, in close agreement with the nominal coverage. Its mean TARP residual is also consistent with zero. At the 68\% credibility level, the ResNet is slightly conservative, with a mean empirical coverage of $0.709 \pm 0.036$, although the deviation from nominal coverage is within the seed-to-seed scatter. The field-level V-CNN also appears to be reasonably competitive. However, its TARP $p$-values vary considerably across seeds, potentially indicating less stable calibration performance for this application. The summary statistic analyses provide larger aggregate parameter recovery errors than the field-level analyses on average. Furthermore, the combined PS+PDF analysis exhibits noticeable undercoverage at the 95\% credibility level, with a mean empirical coverage of $0.915 \pm 0.024$. We compare the various approaches and discuss their physical implications in the following subsections.

\begin{deluxetable*}{lcccccc}

\tablehead{
\colhead{Analysis configuration} & \colhead{Mean MAE} & \colhead{Mean RMSE} & \colhead{68\% cov.} & \colhead{95\% cov.} & \colhead{TARP $p$} & \colhead{$\langle \Delta_{\rm TARP} \rangle$}
}
\startdata
Power spectrum     & $0.301 \pm 0.010$ & $0.374 \pm 0.010$ & $0.674 \pm 0.025$ & $0.946 \pm 0.021$ & $0.985 \pm 0.020$ & $-0.042 \pm 0.025$ \\
PDF                & $0.276 \pm 0.011$ & $0.350 \pm 0.012$ & $0.674 \pm 0.018$ & $0.929 \pm 0.022$ & $0.964 \pm 0.079$ & $-0.019 \pm 0.031$ \\
PS + PDF           & $0.239 \pm 0.007$ & $0.311 \pm 0.006$ & $0.661 \pm 0.026$ & $0.915 \pm 0.024$ & $0.965 \pm 0.079$ & $-0.014 \pm 0.042$ \\
Field level V-CNN       & $0.198 \pm 0.019$ & $0.290 \pm 0.021$ & $0.679 \pm 0.022$ & $0.940 \pm 0.022$ & $0.758 \pm 0.315$ & $-0.033 \pm 0.077$ \\
Field level ResNet & $\mathbf{0.152 \pm 0.014}$ & $\mathbf{0.239 \pm 0.015}$ & $\mathbf{0.709 \pm 0.036}$ & $\mathbf{0.951 \pm 0.016}$ & $\mathbf{0.992 \pm 0.016}$ & $\mathbf{0.009 \pm 0.038}$ \\
\enddata

\caption{Multi-seed performance summary for scalar temperature-calibrated posteriors. The values are averaged over the five train/test seeds, with uncertainties corresponding to the seed-to-seed standard deviations. The field-level ResNet achieves the best overall balance between low parameter recovery errors and satisfactory global posterior calibration. The combined PS+PDF model, while performing best among the summary statistic baselines, yields substantially higher aggregate parameter recovery errors than the field-level ResNet. Boldface highlights the field-level ResNet configuration, which achieves the lowest mean MAE and RMSE among the configurations tested.\label{tab:multiseed}}
\end{deluxetable*}

\subsection{Parameter recovery and physical interpretation} Figure~\ref{fig:mae_method} compares parameter recovery across the analysis configurations, with numerical values presented in Table~\ref{tab:paramsummary}. ResNet achieves lower posterior-mean MAE for $\sigma_8$, $a_{\rm off}$, and $b_{\rm off}$, whereas the combined PS+PDF analysis achieves a lower MAE for $\Omega_m$. These results demonstrate that the gain from field-level inference depends on the parameter we varied in the simulation. The width of the  posterior measures precision, whereas MAE measures recovery accuracy. The narrower posteriors do not by themselves imply calibrated
uncertainties. In our simulations, $\sigma_8$ controls the amplitude of matter fluctuations and also influences the clustering amplitude and intensity distribution of the mock LIM
maps. While the isotropic power spectrum encodes two-point clustering, the one-point PDF characterizes the distribution of intensity in the presence of noise. Neither of these statistics preserves all of the information in the intensity field, including higher-order correlations. Therefore, the reduction in MAE from $0.173$ for PS+PDF to $0.086$ for the field-level analysis using ResNet suggests that the neural network exploits additional information about the morphology and spatial structure of the maps.

The behavior of $\Omega_m$ is more subtle in our case. Another possible explanation for this discrepancy is the CNN architecture itself, as a limited effective receptive field may hinder the network's ability to capture correlations over large spatial scales \citep{Luo2016}. Assessing whether this limitation affects the recovery of $\Omega_m$ would require controlled comparisons across different network architectures. Here, the compressed PS+PDF summary statistics remain quite competitive and even slightly better by MAE alone than the field-level ResNet. This is scientifically plausible. The effects of $\Omega_m$ on the number density of sources and their large-scale clustering can, to some extent, already be captured by the combined PS+PDF statistics. Although the field-level analysis using ResNet remains competitive in this case, it does not outperform the PS+PDF combination. Thus, the benefits of field-level inference appear to depend on parameters, with summary statistics keeping a record of a substantial fraction of the relevant information for certain parameters, even if this is not the case for other parameters.

The astrophysical parameters for intensity maps provide another clear example of the benefits of field-level inference. The parameter $a_{\rm off}$ sets the normalization of the luminosity--SFR relation and therefore directly affects the overall intensity of the maps. This, in turn, shifts the bright end of the pixel intensity distribution and modifies the amplitude of the clustering signal. Here, the field-level inference with ResNet substantially improves parameter recovery, reducing the MAE from $0.462$ to $0.272$. It suggests that the network exploits information in the full maps beyond that captured by the combined PS+PDF statistics. In the same way, the parameter $b_{\rm off}$ affects the relative contributions of rare, highly luminous sources and more typical sources to the total intensity. It can also alter the non-Gaussianity of the intensity distribution in the maps. For this parameter, the field-level ResNet also substantially improves parameter recovery, and it reduces the MAE from $0.274$ to $0.190$. Taken together, Figure~\ref{fig:mae_method} and Table~\ref{tab:paramsummary} demonstrate the benefits of field-level inference for several parameters. We get the largest gain for $\sigma_8$ and the astrophysical parameters, which suggests that the network may exploit additional information associated with the clustering of bright sources and variations in their emissivities.

\begin{deluxetable*}{lccccc}
\tablecaption{Parameter-wise comparison between the field-level ResNet and the strongest summary statistic baseline (PS+PDF), averaged across five seeds.\label{tab:paramsummary}}
\tablehead{
\colhead{Method} & \colhead{Parameter} & \colhead{MAE} & \colhead{68\% cov.} & \colhead{95\% cov.} & \colhead{SBC $p_{\rm mean}$}
}
\startdata
Field level ResNet & $\sigma_8$    & $0.086$  & $0.693$ & $0.953$ & $0.413$  \\
Field level ResNet & $\Omega_m$    & $0.061$  & $0.724$ & $0.954$ & $0.065$  \\
Field level ResNet & $a_{\rm off}$ & $0.272$  & $0.717$ & $0.949$ & $0.224$  \\
Field level ResNet & $b_{\rm off}$ & $0.190$  & $0.701$ & $0.949$ & $0.0099$ \\
\midrule
PS + PDF           & $\sigma_8$    & $0.173$  & $0.649$ & $0.913$ & $0.324$  \\
PS + PDF           & $\Omega_m$    & $0.050$  & $0.683$ & $0.945$ & $0.137$  \\
PS + PDF           & $a_{\rm off}$ & $0.462$  & $0.655$ & $0.905$ & $0.354$  \\
PS + PDF           & $b_{\rm off}$ & $0.274$  & $0.657$ & $0.895$ & $0.296$  \\
\enddata
\tablecomments{The field-level ResNet substantially improves the recovery of $\sigma_8$, $a_{\rm off}$, and $b_{\rm off}$ relative to the strongest summary statistic baseline. The only parameter for which the compressed summary remains slightly more accurate by MAE alone is $\Omega_m$.}
\end{deluxetable*}

\subsection{Global calibration: what TARP implies}
The global calibration behavior is best described by the pooled TARP curves in figure~\ref{fig:tarp}. Even after scalar temperature calibration, all five methods stay reasonably close to the ideal diagonal; at least none of the final posteriors is significantly pathological at a cumulative coverage level. The field-level ResNet has a mean TARP $p$-value of $0.992\pm0.016$ and a mean TARP residual of $0.009\pm0.038$. We find that the improved parameter recovery in the field-level analysis using the ResNet is not accompanied by pathologically narrow posteriors. The TARP curves show no clear departure from nominal coverage, although finite-sample agreement does not rule out residual posterior errors. We therefore find that the calibrated posterior exhibits satisfactory global coverage according to TARP. These findings suggest that, while scalar temperature calibration cannot ensure accurate calibration in all parameter directions, it may improve the calibration of the field-level posterior on average.

The TARP results also highlight the potential utility of post-hoc calibration for parameter inference with LIM. The uncalibrated posteriors obtained through neural density estimation may be well calibrated in some parameter directions but overly narrow in others. Temperature calibration can help improve global calibration while retaining the relative performance of the different inference methods. This may prove useful for future LIM analyses, as improvements in posterior calibration can be achieved without modifying the underlying inference method.

\subsection{SBC reveals parameter-specific miscalibration undetected by TARP}

Figure~\ref{fig:sbc} shows histograms of the ranks of the true parameter values among samples drawn from their inferred marginal posteriors,
pooled across the five train/test splits. Each panel corresponds to one parameter and analysis configuration. For each test,
the rank counts the posterior samples below the true value; dividing by the number of samples gives the rank fraction plotted on the horizontal axis. The vertical axis shows the number of test cases in each rank bin. For calibrated posteriors, these rank fractions should be uniformly distributed, apart from finite-sample fluctuations. A U-shaped histogram would suggest that the posteriors are too narrow, whereas a central excess would suggest that they are too broad \citep{Talts2018}. Thus, deviations from uniformity may indicate errors in the spreads of the posteriors, though a deviation pattern need not uniquely pinpoint its source. In our case, the SBC provides an additional level of parameter-specific diagnostics.

Despite attaining the lowest overall MAE and RMSE, the field-level ResNet exhibits departures from uniformity in its SBC rank histograms, especially for $b_{\rm off}$. The mean SBC $p$-value for $b_{\rm off}$ is much smaller than those for the other parameters, and $\sigma_8$ appears relatively well calibrated in comparison with the other parameters. Both $\Omega_m$ and $a_{\rm off}$ fall between these two cases. Hence, despite satisfactory agreement with both the TARP and empirical coverage diagnostics, there are still indications of miscalibration in the posteriors inferred by the field-level ResNet, most notably for $b_{\rm off}$. The parameter $b_{\rm off}$ determines the slope of the luminosity--SFR relation and thus controls how halos with different star formation rates contribute to the observed line emission. This can therefore modify the non-Gaussian structures present in the intensity maps. It is possible that such behavior provides additional information that allows the field-level ResNet to recover $b_{\rm off}$ more accurately than the summary statistic methods. Nonetheless, accurately characterizing the posterior for this parameter remains challenging.

As noted above, assessing only the average parameter recovery would indicate that the field-level ResNet outperforms the other methods. Likewise, analyzing only the empirical coverage and TARP results would suggest satisfactory global calibration. However, SBC reveals that even though the field-level ResNet achieves the best average parameter recovery and satisfactory empirical coverage, there remains evidence of miscalibration in its inferred posterior for at least one astrophysical parameter. This emphasizes the value of incorporating multiple diagnostic tests when developing a unified inference pipeline such as \texttt{LIMference} to analyze complex LIM data.

\subsection{Parameter-dependent residuals and their astrophysical interpretation}

We show the true versus predicted parameter values conditioned on the astrophysical parameters in Figure~\ref{fig:cond}. The field-level ResNet predictions are color-coded according to whether the true value of the conditioning astrophysical parameter falls within the lower, middle, or upper tertile of its distribution. In this case, we explore whether parameter recovery errors are distributed throughout the validation set or vary across different regions of astrophysical parameter space. Most realizations lie close to the one-to-one line. The exception is the lower tertile of $a_{\rm off}$, where the posterior means of $\sigma_8$ and
$\Omega_m$ cluster near the center of the prior range regardless of the true value. This is consistent with noise-dominated maps, for which the line signal is too faint to constrain the parameters and the posterior reverts toward the prior.
Furthermore, for the astrophysical parameters, there is greater separation between the colored subsets corresponding to the lower, middle, and upper tertiles, particularly for $b_{\rm off}$. Our results suggest that recovery errors may depend on the region of astrophysical parameter space occupied by a given realization. Such behavior is physically understandable since the two parameters affect galaxy emission in different ways, e.g., in terms of the fraction of emission from bright sources and the amplitude of the intensity clustering signal. As discussed above, this kind of behavior can provide useful additional information for field-level parameter recovery, but it can also complicate the accurate estimation of the full joint posterior distribution.

In addition, we can begin to investigate the origin of the remaining calibration issues by analyzing the conditional residuals. However, these analyses do not provide conclusive evidence of posterior miscalibration in these regions. Several avenues for further investigation include more expressive field-level representations, a calibration procedure that more directly incorporates parameter-dependent behavior in the posterior errors, and a wider range of simulated datasets to probe the relationships between cosmological and astrophysical parameters.

\subsection{Posterior comparison for an individual simulated map}

Figure~\ref{fig:posterior} compares the marginal posterior distributions
for an individual simulated map with true parameters
$(\sigma_8,\Omega_m,a_{\rm off},b_{\rm off})
=(0.8397,\,0.3041,\,7.3738,\,1.0919)$.
Posterior samples from the five trained models for each analysis
configuration are pooled for this visualization.
Figure~\ref{fig:posterior} also highlights differences in both the widths of the inferred posteriors and their locations relative to the true parameter values. However, as discussed above, neither the accuracy of parameter recovery nor the reliability of posterior calibration can be established on the basis of a single LIM realization. These properties must be evaluated across the held-out realizations. For this particular LIM realization, we find that the summary statistic approaches tend to yield somewhat broader posteriors than the field-level models. For a few parameters, the posterior means are also closer to the true values for the field-level models. As expected, the joint use of PS and PDF yields a lower aggregate MAE than using either one- or two-point summary statistics separately, since the two types of summary statistics encode partially overlapping but complementary information about the LIM maps. The field-level V-CNN yields narrower posteriors than the power spectrum or
PDF alone for most parameters, and the field-level ResNet provides the
narrowest posteriors for $\sigma_8$, $a_{\rm off}$, and $b_{\rm off}$. For
$\Omega_m$, the combined PS+PDF posterior is narrower than that of the ResNet, consistent with the lower $\Omega_m$ error of PS+PDF in
Table~\ref{tab:paramsummary}.

As illustrated in Figure~\ref{fig:posterior}, in addition to improving overall parameter recovery, the field-level ResNet yields considerably narrower posteriors for this LIM realization, particularly for $\sigma_8$. These results suggest that the field-level ResNet exploits information present in the LIM maps beyond that captured by the summary statistics considered in this work. However, narrower posteriors alone do not establish that the posteriors inferred by the field-level ResNet are well calibrated, as SBC reveals residual miscalibration, particularly for $b_{\rm off}$. Hence, the results in Figures~\ref{fig:posterior}, \ref{fig:tarp}, \ref{fig:sbc}, and \ref{fig:cond} should be interpreted together.

Given the four-dimensional forward model, the noise prescription, and the simulation bank employed in this work, we have shown that field-level simulation-based inference is a viable approach for analyzing LIM data. An outstanding challenge is to address the residual miscalibration in the astrophysical parameters while maintaining the improvements in parameter recovery.

\section{Discussion}
\label{sec:discussion}

The first clear conclusion we have drawn from this work is that field-level inference is not only a sophisticated alternative to summary statistics for the analysis of LIM data, but it is genuinely more informative in the controlled simulation, as shown in this work. Our field-level ResNet reduces the aggregate MAE by approximately 49.5\% relative to the power spectrum alone, 44.9\% relative to the PDF alone, 36.4\% relative to the combined PS+PDF summary, and 23.2\% relative to the V-CNN.  That is not a small gain, and this improvement is also observed over all five seeds, so it is unlikely to simply stem from a lucky train/test split.

The reduced parameter recovery errors encourage us to pursue field-level inference further for LIM. We still advocate the use of summary statistics for their interpretability and ease of comparison with analytical predictions. Indeed, in our analysis, the combined PS+PDF constraints yield smaller recovery errors for $\Omega_m$. However, the lower errors obtained with the field-level ResNet for $\sigma_8$, $a_{\rm off}$, and $b_{\rm off}$ indicate that, even for this simple model, using the full maps is preferable, provided that reliable uncertainty estimates can be obtained. An issue that we still need to address is the parameter-dependent posterior miscalibration revealed by the SBC analysis, particularly for $b_{\rm off}$.

Our second major conclusion concerns posterior validation. For the field-level ResNet, the mean empirical coverage of the 95\% credible intervals is $0.951 \pm 0.016$, close to the nominal 95\% level, and the mean TARP residual is $0.009 \pm 0.038$ (Table~\ref{tab:multiseed}). Yet SBC reveals departures from rank uniformity for $b_{\rm off}$ in all five train/test splits, albeit to varying degrees (Figure~\ref{fig:sbc}). Thus, agreement with these aggregate diagnostics does not guarantee that the posterior uncertainties are well calibrated for all parameters. This is a pertinent lesson for the LIM community. As SBI is increasingly used for map-domain analyses, there may be a tendency to prioritize whichever calibration metric appears most favorable. We strongly advise against this practice. TARP, empirical coverage, and SBC test different aspects of the posterior, and a robust LIM analysis should report all three. TARP and parameter-wise SBC provide complementary diagnostics.

TARP assesses coverage using distances in the joint parameter space  \citep{Lemos2023}, whereas the marginal SBC rank histograms help identify which parameters exhibit calibration errors. With finite test samples, departures affecting individual parameters may be less apparent in the joint diagnostic, depending on the parameter scaling, distance metric, and reference-point distribution. Agreement with the evaluated TARP diagnostic therefore does not exclude the parameter-specific deviations revealed by SBC.

A third key takeaway is that residual calibration issues are most evident in the astrophysical parameters. At the field level, our ResNet appears to recover a well-calibrated posterior for $\sigma_8$ and a reasonably calibrated one for $\Omega_m$. The posterior for the amplitude parameter $a_{\rm off}$ also appears reasonably well calibrated. The most persistent departures from calibration occur for the parameter $b_{\rm off}$. This is perhaps unsurprising. At the field level, the astrophysical parameters may imprint structures on the maps that are partially degenerate with one another. If the posterior is not Gaussian, a network for field-level analysis may capture the overall posterior behavior reasonably well while retaining distortions along certain directions of astrophysical parameters. Our pipeline has the diagnostic tools to reveal such discrepancies, which otherwise could go undetected using a single calibration diagnostic.

We identify three practical implications for future LIM analyses. First, we advocate the use of field-level LIM inference, given the substantial gains in parameter recovery demonstrated in this work. Second, we argue that such analyses should be structured around reusable calibration artifacts rather than one-off training runs, since understanding posterior behavior requires repeated examination from different perspectives. Third, we advocate validation conditioned on astrophysical parameters, since miscalibration in individual parameters should not be overlooked simply because global coverage appears satisfactory. The \texttt{LIMference} pipeline supports this workflow by storing posterior samples, credible intervals, rank arrays, TARP arrays, and combined multi-seed outputs, facilitating further investigation into the presence, nature, and origin of residual posterior miscalibrations.

This study has several limitations that should be considered when extending our analysis to real observational data. It is not yet a survey-specific forecast, nor is it a comprehensive astrophysical treatment of all uncertainties involving line modeling. For simplicity, we restricted the parameter space to four dimensions, and the choice of calibration is global rather than explicitly method-specific within a single run. We therefore regard the current work as a methodological benchmark for assessing the relative information content and posterior behavior that is relevant for the analysis of LIM data within a controlled and reproducible pipeline using SBI. The principal caveat is that the field-level ResNet performs best in terms of aggregate parameter recovery, yet exhibits residual miscalibration according to SBC. For future scientific applications, we plan to address this issue explicitly.

A natural extension of this work would be to move beyond the simplified mapping from halo properties to line luminosities and employ more physically motivated models of galaxy formation. For instance, semi-analytic models and hydrodynamical simulations can be used to predict the star formation rates of galaxies, their gas and metal content, and the physical conditions of the interstellar medium, along with the dependence of these properties on galaxy mass and redshift. These effects may alter the scatter in the luminosity--SFR relation, introduce new parameters that more directly characterize galaxy properties, and modify the connection between dark matter halos and the amplitude and spatial distribution of line emission. Testing different astrophysical models would help disentangle degeneracies between cosmological and astrophysical parameters and establish the relative constraining power of different LIM data representations. This may necessitate broader training suites and renewed assessments of parameter recovery, posterior calibration, and posterior predictive agreement. Finally, validating the inference procedure against alternative astrophysical prescriptions would help assess its robustness to model misspecification.

\section{Conclusions}
\label{sec:conclusions}

In this work, we have compared the inference results obtained from summary statistics and field-level analyses of line intensity maps using the \texttt{LIMference} pipeline. We use a unified framework for training, calibration, and validation. We have then studied how the choice of data representation affects the recovery of cosmological and astrophysical parameters, and the statistical reliability of the inferred posteriors. We have assessed the robustness of our findings across five different train/test splits, using complementary diagnostics to evaluate both parameter recovery and posterior calibration. Our main results are as follows.

\begin{enumerate}

\item The field-level ResNet achieves the lowest aggregate mean absolute error (MAE) of the posterior means among all methods studied ($0.152\pm0.014$), outperforming both the V-CNN ($0.198\pm0.019$) and PS+PDF ($0.239\pm0.007$) methods. The improvements are parameter-dependent. The ResNet outperforms PS+PDF for three of the parameters ($\sigma_8$, $a_{\rm off}$, and $b_{\rm off}$), while PS+PDF performs better for $\Omega_m$ (see Tables~\ref{tab:multiseed} and~\ref{tab:paramsummary}).

\item While PS+PDF is the best-performing summary statistic representation, it yields substantially higher aggregate parameter recovery errors than the field-level ResNet.

\item Following scalar temperature calibration, the field-level ResNet exhibits satisfactory TARP behavior and achieves near-nominal empirical coverage of the posterior credible intervals.

\item However, SBC reveals residual miscalibration in the posterior distribution inferred by the field-level ResNet for the parameter $b_{\rm off}$.

\item To ensure reliable SBI for LIM, multiple diagnostics, including parameter recovery errors, empirical coverage, TARP, and SBC, should therefore be used together to validate the inferred posteriors.

\end{enumerate}

In this controlled setting, field-level SBI appears to extract substantially more information from LIM maps than approaches based on summary statistics. The key challenge for field-level SBI is now to ensure that the inferred posteriors are sufficiently well calibrated to support reliable cosmological inference. The \texttt{LIMference} pipeline was developed specifically to identify and address such challenges.

\section*{Acknowledgments}

\begin{acknowledgments}
AR acknowledges support from NASA under award number 80NSSC18K1014939. MH is supported by the Simons Collaboration on Learning the Universe as well as Ashvin B. Chhabra and Daniela Bonafede-Chhabra Membership, the Ambrose Monell Foundation, and the IBM Einstein Fellowship. ARP was supported by NASA under award numbers 80NSSC18K1014, NNH17ZDA001N, and
80NSSC22K0666, and by the NSF under award number 2108411. The Flatiron Institute is supported by the Simons Foundation.
\end{acknowledgments}

We used Claude and OpenAI Codex to help improve code efficiency and edit portions of the manuscript for grammar and style. The authors reviewed all manuscript and code changes, checked the analyses and results, and take responsibility for the content of this work.
\software{
sbi \citep{Tejero-Cantero2020},
PyTorch \citep{Paszke2019},
NumPy \citep{Harris2020},
Matplotlib \citep{Hunter2007},
nbodykit \citep{nbodykit},
FastPM \citep{Fastpm},
LIMpy \citep{limpy}
}

\bibliographystyle{aasjournal}
\bibliography{citation}

\end{document}